\documentclass[conference]{IEEEtran}

\usepackage[T1]{fontenc}
\usepackage{times}
\usepackage{amsmath}
\usepackage{graphicx}
\usepackage{booktabs}
\usepackage{multirow}
\usepackage{caption}
\usepackage{listings}
\usepackage{xcolor} 
\usepackage[most]{tcolorbox}
\usepackage{url}
\usepackage{hyperref}

\newtcolorbox{takeaway}{
  enhanced,
  colback=gray!8,
  colframe=gray!45,
  boxrule=0.4pt,
  arc=1pt,
  left=4pt, right=4pt, top=3pt, bottom=3pt,
  fontupper=\small,
}

\begin{document}

\title{How Much Should the AI Write? Lessons from\\Rewriting TeX in Rust}

\author{
\IEEEauthorblockN{Elliott Wen, Yu-Cheng Tu, Ewan Tempero}
\IEEEauthorblockA{\textit{University of Auckland}, Auckland, New Zealand}
}

\maketitle

\begin{abstract}
As AI agents become increasingly capable of understanding and generating code,
they offer a new opportunity to modernize legacy software that is too critical
to retire yet too costly to rewrite manually. We present a case study of using
AI agents to modernize pdfTeX, which remains widely used in scientific
publishing but whose core is still implemented in WEB, a literate-programming
dialect of Pascal dating back to the early 1980s. Our goal is to produce a
rewrite that preserves full compatibility with the original engine while
improving maintainability. We compare two AI-assisted translation strategies:
(1)~a rule-based approach that uses a lexer and parser for syntax-directed
translation, followed by targeted AI-assisted refinement; and (2)~an
end-to-end approach in which an AI agent directly translates the source into
idiomatic Rust. We evaluate the two approaches in terms of human effort, AI
token usage, runtime performance, and maintainability. Neither approach is
universally superior, and the two exhibit distinct trade-offs. The rule-based
approach requires substantially more human involvement, with 38 human turns
(messages from the engineer to the agent), but uses $3.4\times$ fewer AI
tokens and achieves near-parity performance. In contrast, the end-to-end
approach requires only four human turns and produces more maintainable code,
with $130\times$ fewer Clippy warnings per thousand lines of code and no
unsafe functions.
\end{abstract}

\section{Introduction}

Many widely used software systems were written decades ago and remain
dependent on programming languages and development practices that are no
longer common. Rewriting such systems in modern languages can improve their
maintainability, but doing so by hand is generally expensive.

Recently, large language models (LLM) agents have become increasingly capable
of understanding and generating code, making them a promising tool for legacy
software modernization. Existing work has explored their use in modernizing
long-established programming languages such as C and COBOL into languages
such as Rust and Python~\cite{nitin2025c2saferrust}, \cite{yuan2026ptrtrans},
\cite{hans2025cobol}. However, much less is known about how well these
approaches generalize to legacy software written in less conventional
languages and programming paradigms.

This paper presents a case study of such a legacy system, pdfTeX, a widely
used typesetting engine that plays an important role in scientific
publishing. It is distributed with every major TeX distribution, serves as a
standard tool for converting LaTeX source into PDF, and is used by arXiv to
compile preprint submissions. Its core is written in
WEB~\cite{knuth1984literate}, a literate-programming dialect of Pascal
developed in the early 1980s for which limited documentation is available.
WEB presents distinct challenges for AI-assisted rewriting. Its source
combines documentation and code through a relatively obscure
literate-programming paradigm. Its control flow relies heavily on labeled
jumps, and its data is represented using manually managed arrays rather than
named structures.

Our study aims to rewrite the engine while maintaining full behavioral
compatibility; given the same input, the rewritten engine should produce
output identical to that of the original pdfTeX. We also seek to improve
maintainability by reimplementing the core in Rust and replacing
hand-managed memory and goto-driven control flow with abstractions that are
more amenable to human comprehension and automated analysis. We adopt two
established approaches to AI-assisted code migration:
\begin{enumerate}
  \item Rule-based translation: We first build a lexer and parser for the WEB
  source and use them to perform syntax-directed translation into Rust. We
  then apply a sequence of source transformations, such as goto elimination
  and idiomatic-Rust rewriting, to improve maintainability.
  \item End-to-end AI retranslation. We instead provide the original source
  directly to an AI agent and ask it to produce an idiomatic Rust
  reimplementation.
\end{enumerate}

We evaluated the two rewritten engines on 500,000 preprint source projects
from arXiv, measuring human effort, AI token usage, runtime performance, and
maintainability. The two strategies exhibit substantially different
trade-offs. The rule-based approach requires continuous engineer
involvement, with 38 messages (i.e., human turns) from the engineer to the
agent throughout the translation process. It uses $3.4\times$ fewer AI tokens
and achieves near-parity runtime performance with the original, but produces
less maintainable code: 84.9\% of its functions are marked unsafe, and it
triggers $130\times$ more Clippy warnings per thousand lines than the
end-to-end approach. In contrast, the end-to-end approach requires only four
human turns and produces code with no unsafe functions and substantially
fewer Clippy warnings, but runs $1.7\times$ slower than the original. These
results suggest that neither strategy is universally superior: the
rule-based approach favors lower AI and runtime costs, while the end-to-end
approach favors lower engineering effort and greater maintainability.

To support reproducibility, we release our rule-based transformation
pipeline and both rewritten engines on GitHub (anonymized for double-blind
review).

\section{Related Work}

Prior work on translating legacy code into modern languages mainly adopts the
following two approaches.

\noindent\textbf{Rule-based translation with AI-assisted refinement:} Before
the emergence of LLM-based agents, legacy software migration primarily relied
on rule-based transpilers and syntax-directed translation. These approaches
can preserve program behavior, but often carry over the idioms and structure
of the source language into the translated code. C2Rust~\cite{c2rust} is a
prominent recent example: it translates C into behaviorally equivalent Rust,
but the resulting code remains largely unsafe and closely resembles the
structure of the original C source. More recent work combines such
translators with LLM agents to improve the maintainability of the translated
code. For example, C2SaferRust~\cite{nitin2025c2saferrust} takes
C2Rust-generated code and uses an LLM to rewrite it into safer Rust on a
function-by-function basis, validating each rewritten function through
differential testing against its original C implementation. Our rule-based
strategy follows this general design.

\noindent\textbf{End-to-end AI translation:} Rather than relying on
hand-written translation rules, this approach provides the source program
directly to an LLM agent and asks it to generate an implementation in the
target language. It has been applied to a range of legacy languages.
Ranasinghe et al.~\cite{ranasinghe2025fortran} migrate scientific Fortran
programs to C++ and evaluate whether the generated code compiles and
reproduces the original outputs. For COBOL, recent work~\cite{hans2025cobol}
has explored migrating mainframe business applications to modern languages
such as Java. For C, PtrTrans~\cite{yuan2026ptrtrans} translates entire
projects to Rust by first building a knowledge graph of how pointers are used
across the project and then providing it to the LLM to guide the
translation. Such translations can introduce subtle bugs and therefore
benefit from an oracle-guided iterative repair process~\cite{pan2024lost},
\cite{zhang2025scalable}. Our end-to-end strategy follows this general
design.

Existing work has focused primarily on long-established languages such as C
and Fortran, and less is known about how well these approaches generalize to
legacy software written in less conventional languages and programming
paradigms. One such system is pdfTeX. It is written in WEB, a
literate-programming dialect of Pascal dating back to the early 1980s. In
this paper, we rewrite pdfTeX in Rust using two AI-assisted strategies and
compare their effectiveness.

\section{Methodology}

Our rewrite of pdfTeX has two primary goals. \textbf{1) Full Compatibility:}
Every document that compiles with the original pdfTeX should also compile
with the rewritten engine, and both engines should produce pixel-identical
rendered pages. The rewrite must therefore reproduce every typesetting
decision made by the original, including line breaks, page breaks, and the
placement of individual glyphs and rules. \textbf{2) High Maintainability:}
The rewritten engine should be easier for engineers to maintain than the
original. It should eliminate obsolete programming paradigms by replacing
labeled goto statements and manually managed memory arrays with structured
control flow and typed data structures. It should also follow idiomatic Rust
practices, such as organizing distinct aspects of the engine's logic into
separate crates (Rust's units of compilation and packaging), minimizing the
use of unsafe code, and reporting errors through Rust's Result type.

\begin{figure}[t]
\begin{lstlisting}
@d box_node_size=7
  {number of words to allocate for a box node}
@d width_offset=1
  {position of |width| field in a box node}
@d width(#) == mem[#+width_offset].sc
  {width of the box, in sp}
...

@ The |new_null_box| function returns a pointer to an
|hlist_node| in which all subfields have the values
corresponding to `\.{\\hbox\{\}}'. ...

@p function new_null_box:pointer; {creates a new box node}
var p:pointer; {the new node}
begin p:=get_node(box_node_size); type(p):=hlist_node;
subtype(p):=min_quarterword;
width(p):=0; depth(p):=0; height(p):=0;
shift_amount(p):=0; list_ptr(p):=null;
glue_sign(p):=normal; glue_order(p):=normal;
set_glue_ratio_zero(glue_set(p));
new_null_box:=p;
end;
\end{lstlisting}
\caption{An excerpt from pdftex.web.}
\label{fig:web-excerpt}
\end{figure}

\subsection{Input: The pdfTeX WEB Source}

We take the pdfTeX source from the TeX Live 2026 source tree, which contains
pdfTeX version 1.40.29. Its main file, pdftex.web, is a WEB program that
interleaves \TeX-formatted documentation with Pascal code in numbered
sections. Fig.~\ref{fig:web-excerpt} shows an excerpt, where lines starting
with @d define macros, @ starts a new section with its commentary, and @p
starts its Pascal code.

This file alone does not describe the engine that TeX Live ships. WEB
supports change files, which modify a program without editing the master
source: each change lists lines to match in the original and the lines that
replace them. TeX Live applies a sequence of change files to pdftex.web.
These add features that the master source lacks, such as encTeX character
re-encoding and SyncTeX, which links positions in the output back to the
source. We apply the same change files in the order TeX Live uses and merge
them into pdftex.web. This WEB file, with its documentation intact, is the
input to both translation strategies. The merged file is 1.7\,MB in size and
comprises 43,231 lines.

\subsection{Test Oracle}

To determine whether the rewritten engine behaves equivalently to the
original, we require a test oracle. We use 500,000 documents sampled from
arXiv's bulk source archive as test inputs. The sample is drawn from a
January 2026 snapshot of the archive, covering submissions from 2010 to 2025.
To capture the diversity of packages and writing styles, we stratify the
sample by submission year and primary subject category, with each stratum
sampled in proportion to its representation in the archive. Because most
submissions contain multiple files, we identify the main file as the one
containing the document preamble and retain all accompanying files,
including source files, figures, and style files.

We compile each document with both the original pdfTeX and the rewritten
engine and compare their outputs. We do not compare the resulting PDFs byte
for byte, as two PDFs can differ at the binary level while producing
visually identical pages. For example, PDFs may contain different timestamps
or document identifiers, or encode the same content using different
compression settings or font subset names. Instead, we normalize both PDFs by
removing non-semantic metadata and decompressing their content streams. We
then render each page at a fixed resolution and compare the resulting images
pixel by pixel. A document passes only if both engines compile it
successfully and every corresponding page is pixel-identical. Each failure
reveals a behavioral discrepancy between the rewritten and original engines
and can therefore direct the agent or engineer toward functionality that has
not yet been reproduced correctly.

\subsection{Rule-Based Translation}

We first build a lexer and parser that read the WEB source file and construct
a syntax tree. We then apply a sequence of rule-based passes that
progressively transform the tree for higher maintainability:
\begin{enumerate}
  \item \textbf{Crate Partitioning:} A WEB program is organized like a book,
  with its code divided into chapters that typically focus on different
  topics, such as string handling, error reporting, or line breaking. We use
  these chapters as the initial boundaries for splitting the program into
  Rust crates, assigning each routine to the crate for its chapter. This
  initial split may create cyclic dependencies, because WEB allows an earlier
  chapter to use definitions introduced in a later one, whereas Rust does
  not. We address this by constructing a dependency graph over top-level
  definitions, collapsing strongly connected components, and moving
  definitions into earlier crates as necessary until every crate depends only
  on crates that precede it.
  \item \textbf{Global State Translation:} pdfTeX declares global variables
  across sections scattered throughout the WEB file. The translator collects
  these declarations, in program order, into the fields of a single Rust
  struct called \texttt{Engine}. Each routine is then translated into an
  unsafe method on \texttt{Engine} that takes a mutable reference to the
  engine, while references to global variables become field accesses through
  that reference.
  \item \textbf{Construct Translation:} This pass handles goto statements, for
  which Rust provides no direct equivalent. The pass classifies each jump
  according to the position of its target label. A jump to the end of a
  routine is translated into a return statement; a forward jump is translated
  into a break statement that exits a labeled block ending at the target
  label; and a backward jump is translated into a continue statement
  targeting a labeled loop beginning at the target. When multiple labels
  share a statement list, the pass introduces a loop that dispatches on a
  state variable, with one state corresponding to each label.
\end{enumerate}
After these passes, every node in the syntax tree corresponds directly to a
Rust construct, and an emitter prints the tree as Rust source code. The
resulting workspace is then compiled with the standard Rust toolchain and
checked against the test suite.

Once a behaviorally equivalent Rust program has been generated, we apply a
series of AI-assisted refinements to improve its maintainability. These
refinements address three main weaknesses in the generated code:
\begin{enumerate}
  \item \textbf{State Machine Restructuring:} For routines with multiple
  labels, the translation introduces dispatch loops that preserve the
  original behavior but obscure the underlying control flow. The agent
  rewrites each such state machine into structured control flow, using
  constructs such as conditionals, loops, and early returns to express the
  same logic without an explicit state variable.
  \item \textbf{Unsafe Reduction:} The rule-based translation initially marks
  every method as unsafe. We reduce these markings through an iterative
  process. First, we remove the unsafe keyword, recompile the program, and
  collect the resulting compiler errors. We then ask the agent to group the
  errors by their underlying causes and estimate, for each group, the amount
  of code that would need to change. The engineer reviews these estimates and
  selects which groups to address. Some groups are straightforward to fix,
  such as unchecked integer conversions that can be replaced with checked
  alternatives. Others would require substantial architectural changes and
  are therefore left unchanged, such as eliminating direct access to the
  shared memory array used by nearly every routine.
  \item \textbf{Variable Renaming:} The WEB source relies heavily on short,
  generic local variable names (e.g., i and j). These names provide little
  insight into a variable's purpose, particularly in long routines where the
  same name may serve different roles. The agent infers each variable's role
  from its usage and the commentary in the corresponding WEB section, and
  renames it accordingly.
\end{enumerate}

\subsection{End-to-End AI Translation}

In the end-to-end strategy, a Claude Opus 5.5 AI agent directly translates
the WEB source into a Rust engine. The translation proceeds through the
following phases.

\noindent\textbf{Planning:} We first prompt the agent to enter plan mode with
three inputs: the merged WEB source, the rewrite goals described above, and
access to the arXiv test oracle. The agent then analyzes the WEB program and
proposes a decomposition of the engine into Rust crates, such as input
handling, macro expansion, line breaking, page building, and output
generation. For each crate, the plan identifies the data types and
interfaces it exposes, as well as its dependencies on other crates. An
engineer reviews and approves this decomposition before implementation
begins.

\noindent\textbf{Implementation:} Once the plan is approved, the agent
implements the crates defined in the plan. To reduce implementation time,
our prompt encourages the use of subagents. Crates with no dependencies on
one another can be implemented in parallel, while a crate that depends on
another is implemented only after the required dependency is available. Each
subagent implements its assigned crate, verifies that it compiles, and writes
simple unit tests for it.

\noindent\textbf{Integration and repair:} Once all crates are in place, the
main agent assembles the complete engine and runs the arXiv test suite. For
each failing document, it locates the first point at which the two outputs
diverge, identifies the responsible crate, and dispatches a subagent to
repair it. The cycle repeats until every document passes. The engineer takes
a human turn only when the agent cannot make progress on its own, for
example when repeated repairs fail to resolve a discrepancy. In such cases,
the engineer diagnoses why the agent is stuck and points it toward the cause.

\section{Evaluation}

We assign each strategy to a different senior software engineer. Both
engineers have extensive experience contributing to large open-source
projects, such as PyTorch, but no prior experience with pdfTeX or WEB. We
evaluate the two strategies from two perspectives: the cost of producing
each rewrite and the quality of the resulting engines.

\subsection{Engineering Effort}

We measure engineering time as the number of hours an engineer actively
spent working on a strategy. We also count human turns, where each message
the engineer sends to the agent counts as one turn.

\noindent\textbf{Rule-based:} The rule-based strategy required 7 hours of
engineering time. The engineer first spent about 3 hours studying the
overall structure of pdfTeX and the features of the WEB language before
directing the agent to implement the lexer and parser. Most of the remaining
time was spent in an iterative refinement loop, in which the engineer
examined the WEB source alongside the intermediate Rust output, identified
transformations that could make the generated code more idiomatic Rust, and
asked the agent to implement them. This process continued until the engineer
judged that further passes would require disproportionate engineering
effort. In total, the rule-based strategy involved 38 human turns. Of these,
17 were implementation instructions, in which the engineer asked the agent to
introduce a new transformation or correct an existing one, while the
remaining 21 were consultations that did not directly request code changes.
These consultations were used either to understand unfamiliar parts of the
pdfTeX codebase or to explore alternative designs for a transformation pass.
For example, before implementing the pass that removes goto statements, the
engineer asked the agent to propose candidate algorithms, explain how they
worked, and compare their implementation complexity and robustness. These
interactions show that the rule-based strategy involved substantial
co-design between the engineer and the AI agent.

\begin{table}[t]
\caption{AI token usage, estimated API cost, and AI time by phase.}
\label{tab:ai-usage}
\centering
\footnotesize
\begin{tabular}{@{}llrrr@{}}
\toprule
Strategy & Phase & Tokens (M) & Cost (\$) & Time (h) \\
\midrule
Rule-based & Lexer and parser       &   150 &    42 &   0.2 \\
           & Translation passes     &   450 &   126 &   0.7 \\
           & State machines         &   200 &    56 &   0.3 \\
           & Unsafe reduction       &   350 &    98 &   0.6 \\
           & Variable renaming      &   110 &    30 &   0.2 \\
\cmidrule(l){2-5}
           & Total                  & 1,260 &   352 &   2.0 \\
\midrule
End-to-end & Planning               &    50 &    14 &   0.3 \\
           & Implementation         & 1,070 &   307 &  13.0 \\
           & Integration and repair & 3,190 &   917 & 126.0 \\
\cmidrule(l){2-5}
           & Total                  & 4,310 & 1,238 & 139.3 \\
\bottomrule
\end{tabular}
\end{table}

In contrast, the end-to-end strategy required only about one hour of
engineering time. Unlike the rule-based strategy, the engineer did not study
pdfTeX or the WEB language beforehand. Instead, the agent performed this
analysis during planning, and the engineer only developed enough
understanding of the codebase to review the resulting plan. The process
involved just four human turns, none of which required the engineer to
specify or write code. The first occurred when the agent asked whether
pdfTeX's untyped memory array should be replaced with typed Rust data
structures, and the second when the agent presented its revised plan for
review and approval. The remaining two turns occurred during repair, when
the agent was unable to resolve discrepancies after repeated attempts. In
one case, the rewritten engine produced different line breaks for a small
set of documents containing right-to-left text encoded in UTF-8. The agent
repeatedly modified the line-breaking logic, but the actual cause was that it
had omitted the WEB functionality responsible for placing such text. The
issue was resolved only after the engineer asked the agent to compare its
line-breaking implementation directly against the original WEB source, which
led it to identify the missing functionality.

\begin{takeaway}
Takeaway 1: The two strategies place human effort at different stages of the
development process. In the rule-based strategy, effort is concentrated on
understanding the codebase and co-designing transformation passes with the
agent. In the end-to-end strategy, it shifts toward reviewing the agent's
understanding and providing guidance when the agent is unable to make
further progress independently.
\end{takeaway}

\subsection{AI usage and cost}

We measure token usage from the agent's session logs across all sessions. We
estimate the corresponding cost from the Claude Opus 5.5 API list prices at
the time of writing (\$4 per million input tokens, \$20 per million output
tokens, and \$0.20 per million input tokens served from the prompt cache).
We also measure AI time as the cumulative hours during which agents were
running. Table~\ref{tab:ai-usage} reports the results, broken down by phase.

The rule-based strategy required about 2 hours of AI time, compared with
roughly 140 hours for the end-to-end strategy. For the end-to-end strategy,
approximately 20 minutes were spent on planning, 13 hours on implementation,
and 126 hours on integration and repair. These figures are cumulative across
subagents; in wall-clock time, the complete run took approximately six days.

In terms of tokens, the end-to-end strategy consumes approximately 4.31
billion, $3.4\times$ the 1.26 billion consumed by the rule-based strategy, at
an estimated cost of \$1,238 versus \$352 ($3.5\times$). Most of this
difference arises during integration and repair, which accounts for
approximately three quarters of the end-to-end tokens. During this phase,
the agent identified and fixed 289 distinct bugs in its first complete
engine. Many of them affected only a handful of documents and therefore
surfaced one at a time, and each required its own repair cycle, in which the
agent rereads the relevant WEB sections and the affected crate to locate the
source of the divergence. Many discrepancies required several such cycles to
resolve. The rule-based strategy, by contrast, uses the agent to build a
compact translator rather than the engine itself. Once a transformation pass
is correct, it applies automatically to every matching construct in the
source.

\begin{takeaway}
Takeaway 2: The two strategies split time between human and AI in opposite
proportions: the rule-based strategy relies mainly on engineering time and
uses little AI time, whereas the end-to-end strategy trades nearly all
engineering time for a large amount of AI time.
\end{takeaway}

\begin{takeaway}
Takeaway 3: Using AI to build a reusable translator is generally cheaper
than using it to write the target code directly, because a fix to the
translator applies to all matching instances, whereas errors in directly
written code must be found and repaired one by one.
\end{takeaway}

\subsection{Runtime performance and memory}

We compare the runtime and peak memory usage of each rewritten engine with
those of the original pdfTeX. For each document in the test suite, we
compile it with all three engines on the same machine, record the wall-clock
time and the peak resident set size, and report the geometric mean of the
ratios relative to the original engine.

The rule-based engine runs at $1.1\times$ the runtime of the original and
uses 13\% more memory. This modest overhead is expected because the
translation largely preserves the original engine design, including its data
layout and access patterns. The remaining cost likely arises from
Rust-specific implementation details, such as bounds checks on array
accesses, dispatch loops introduced to replace \texttt{goto} statements, and
the capacity growth policy of dynamic arrays, which may reserve more memory
than the original statically sized arrays.

\begin{table}[t]
\caption{Maintainability metrics of the engines.}
\label{tab:maintainability}
\centering
\footnotesize
\setlength{\tabcolsep}{3pt}
\begin{tabular}{@{}lrrr@{}}
\toprule
 & \multicolumn{2}{c}{Rule-based} & \\
\cmidrule(lr){2-3}
Metric & Unrefined & AI Refined & End-to-end \\
\midrule
Size (KLOC) & 58.0 & 60.9 & 55.8 \\
\midrule
\multicolumn{4}{@{}l}{\textit{Code smells}} \\
\quad Clippy warnings/KLOC & 95.0 & 79.2 & 0.61 \\
\midrule
\multicolumn{4}{@{}l}{\textit{Understandability}} \\
\quad Cognitive complexity (p50/p90/p99) & 7/120/950 & 6/68/483 & 2/9/25 \\
\quad Code with complexity $>$15 & 72\% & 65\% & 11\% \\
\quad Maximum cyclomatic complexity & 620 & 451 & 71 \\
\quad Maintainability Index (median) & 58.0 & 62.6 & 69.1 \\
\midrule
\multicolumn{4}{@{}l}{\textit{Safety}} \\
\quad Functions marked unsafe & 100\% & 84.9\% & 0\% \\
\quad Unsafe lines/KLOC & 950 & 829 & 0 \\
\midrule
\multicolumn{4}{@{}l}{\textit{Legacy idioms}} \\
\quad Mutable globals still in use & 60 & 53 & 0 \\
\quad State-dispatch loops & 120 & 41 & 0 \\
\quad Labeled break/continue & 900 & 659 & 39 \\
\quad Functions returning Result & 20 & 20 & 271 \\
\bottomrule
\end{tabular}
\end{table}

The end-to-end engine, by contrast, runs $1.7\times$ slower and uses
$1.5\times$ as much memory. A likely cause is the replacement of pdfTeX's
untyped memory array with typed Rust data structures. In the original
design, token and node lists can be shared simply by passing indices into
this array. In the rewritten engine, these lists become owned Rust objects,
and the agent often satisfies ownership constraints by copying them instead
of sharing them. Because such copies occur in performance-critical paths,
including macro expansion and box construction, they increase both runtime
and memory usage.

\begin{takeaway}
Takeaway 4: The rule-based strategy achieves better performance because it
preserves the original design, which was carefully optimized for speed and
memory. The end-to-end strategy departs from this design in pursuit of
idiomatic code and pays a performance cost.
\end{takeaway}

\subsection{Maintainability}

We compare the maintainability of three codebases: the end-to-end engine,
and the rule-based engine before and after the AI-assisted refinement
passes. Comparing the two rule-based versions allows us to isolate the
effect of these passes. Following prior work, we evaluate maintainability
using the following metrics:
\begin{enumerate}
  \item \textit{Code smells.} We run Clippy~\cite{clippy}, the official Rust
  linter, and count the warnings raised by its default lints, which flag code
  that is unnecessarily complex, non-idiomatic, or likely incorrect. We
  report warnings per thousand lines of code (KLOC).
  \item \textit{Understandability.} We measure cognitive
  complexity~\cite{campbell2018cognitive}, which penalizes nesting and
  disruptions to linear control flow and therefore captures the convoluted
  control flow that can result from translating goto statements. We also
  report cyclomatic complexity and the Maintainability
  Index~\cite{oman1992metrics}. All three metrics are computed per function
  using rust-code-analysis~\cite{ardito2020rca}.
  \item \textit{Safety.} We measure how much code is unsafe, because Rust's
  memory-safety guarantees apply only outside unsafe code.
  \item \textit{Legacy idioms.} We count constructs that our rewrite goals
  seek to eliminate: mutable global variables, state-dispatch loops and
  labeled jumps introduced when translating goto statements, and
  error-handling patterns that bypass Result, Rust's standard type for
  recoverable errors.
\end{enumerate}

The key observation is that the end-to-end engine is substantially more
maintainable than the rule-based engine across all metrics, even though the
two code bases are of similar size (55.8 and 60.9 KLOC). For code smells, the
end-to-end engine produces only 0.61 Clippy warnings per KLOC, compared with
79.2 for the refined rule-based engine. Most warnings in the latter arise
from artifacts of mechanical translation, such as unnecessary casts,
redundant parentheses, and nested else-if chains that could be simplified.

For understandability, the end-to-end engine has lower cognitive complexity
across the entire distribution: its median, 90th-percentile, and
99th-percentile values are 2, 9, and 25, compared with 6, 68, and 483 for the
refined rule-based engine. Likewise, only 11\% of the end-to-end code lies in
functions above the commonly used threshold of 15, whereas this proportion
rises to 65\% in the refined rule-based engine. This pattern is also
reflected in the other complexity and maintainability measures: the maximum
cyclomatic complexity is 71 for the end-to-end engine, compared with 451 for
the rule-based engine, while the median Maintainability Index is 69.1 versus
62.6. The highest complexity values are concentrated in several of pdfTeX's
largest procedures, whose long case statements and goto-derived dispatch
loops introduce hundreds of decision points within individual functions.

For safety, the end-to-end engine contains no unsafe code, whereas 84.9\% of
functions in the AI-refined rule-based engine remain marked unsafe,
corresponding to 829 lines of unsafe code per KLOC. The unsafe code is
concentrated in architecturally difficult cases, such as direct access to
the shared memory array, while simpler sources of unsafety can be eliminated
mechanically.

The same pattern appears for legacy idioms. The refined rule-based engine
still contains 53 mutable globals to interact with third-party C libraries,
41 state-dispatch loops, and 659 labeled break and continue statements, and
uses Rust's Result type in only 20 functions. By contrast, the end-to-end
engine contains no mutable globals or dispatch loops, only 39 labeled jumps,
and uses Result in 271 functions.

Comparing the unrefined and refined rule-based engines shows that the
AI-assisted passes improve maintainability, but only to a limited extent.
State-machine restructuring has the largest effect, reducing the number of
dispatch loops from 120 to 41 and the proportion of code above the
cognitive-complexity threshold from 72\% to 65\%. Unsafe reduction decreases
the proportion of unsafe functions from 100\% to 84.9\%, while Clippy
warnings fall from 95.0 to 79.2 per KLOC. Despite these improvements, the
refined rule-based engine remains substantially less maintainable than the
end-to-end engine across every metric. We attribute this gap to the largely
local nature of the AI-assisted passes: they simplify individual functions
and remove specific translation artifacts, but do not restructure the global
architecture inherited from the original rule-based translation.

\begin{takeaway}
Takeaway 5: The end-to-end strategy produces markedly more idiomatic and
maintainable code, whereas the rule-based strategy retains much of the
structure of the original, including its unsafe style and goto-derived
control flow.
\end{takeaway}

\begin{takeaway}
Takeaway 6: AI-assisted transformation passes improve the maintainability of
the rule-based engine, but their effect is limited as they only refine the
generated code locally.
\end{takeaway}

\section{Conclusion}

We compared two strategies for rewriting pdfTeX from WEB into Rust:
rule-based translation followed by AI-assisted refinement, and end-to-end
translation by an AI agent. The rule-based approach required more human
interaction but consumed $3.4\times$ fewer AI tokens and achieved
performance close to that of the original engine. In contrast, the
end-to-end approach produced substantially more maintainable code, but at a
higher runtime cost. Neither strategy is uniformly superior; the preferred
approach depends on the relative importance of engineering effort, AI
compute budget, and runtime performance.

Our study has several limitations. Each strategy was implemented by two
engineers, evaluated on a single legacy system, and carried out using a
single AI model, so the absolute measurements should be interpreted with
some caution. The maintainability of the rule-based engine also depends on
the amount of engineering effort invested and the point at which refinement
is stopped; additional human effort could further improve its
maintainability. Nevertheless, the broader trade-offs we observe stem from
how the two strategies divide work between human engineers and AI agents. We
therefore expect similar patterns to arise in other legacy systems with
comparable characteristics.

\bibliographystyle{IEEEtran}
\bibliography{references}

@article{nitin2025c2saferrust,
  author  = {Nitin, V. and Krishna, R. and do Valle, L. L. and Ray, B.},
  title   = {C2 SaferRust: Transforming C Projects into Safer Rust with NeuroSymbolic Techniques},
  journal = {IEEE Transactions on Software Engineering},
  year    = {2025}
}

@article{yuan2026ptrtrans,
  author  = {Yuan, Z. and others},
  title   = {Project-Level C-to-Rust Translation via Pointer Knowledge Graphs},
  journal = {Proceedings of the ACM on Software Engineering},
  volume  = {3},
  number  = {FSE},
  pages   = {3675--3698},
  year    = {2026}
}

@inproceedings{hans2025cobol,
  author    = {Hans, S. and others},
  title     = {Automated Testing of COBOL to Java Transformation},
  booktitle = {Proceedings of the 33rd ACM International Conference on the Foundations of Software Engineering},
  pages     = {227--237},
  year      = {2025}
}

@article{knuth1984literate,
  author  = {Knuth, D. E.},
  title   = {Literate Programming},
  journal = {The computer journal},
  volume  = {27},
  number  = {2},
  pages   = {97--111},
  year    = {1984}
}

@misc{c2rust,
  author       = {Immunant},
  title        = {{C2Rust}},
  howpublished = {\url{https://github.com/immunant/c2rust}}
}

@inproceedings{ranasinghe2025fortran,
  author    = {Ranasinghe, N. R. and others},
  title     = {LLM-Assisted Translation of Legacy Fortran Codes to C++: A Cross-Platform Study},
  booktitle = {Proceedings of the 1st Workshop on AI and Scientific Discovery: Directions and Opportunities},
  pages     = {58--69},
  year      = {2025}
}

@inproceedings{pan2024lost,
  author    = {Pan, R. and others},
  title     = {Lost in Translation: A Study of Bugs Introduced by Large Language Models while Translating Code},
  booktitle = {Proceedings of the IEEE/ACM 46th International Conference on Software Engineering},
  pages     = {1--13},
  year      = {2024}
}

@article{zhang2025scalable,
  author  = {Zhang, H. and David, C. and Wang, M. and Paulsen, B. and Kroening, D.},
  title   = {Scalable, Validated Code Translation of Entire Projects using Large Language Models},
  journal = {Proceedings of the ACM on Programming Languages},
  volume  = {9},
  number  = {PLDI},
  pages   = {1616--1641},
  year    = {2025}
}

@misc{clippy,
  author       = {{Rust Project}},
  title        = {Clippy},
  howpublished = {\url{https://github.com/rust-lang/rust-clippy}}
}

@inproceedings{campbell2018cognitive,
  author    = {Campbell, G. A.},
  title     = {Cognitive Complexity: An Overview and Evaluation},
  booktitle = {Proceedings of the 2018 international conference on technical debt},
  pages     = {57--58},
  year      = {2018}
}

@inproceedings{oman1992metrics,
  author    = {Oman, P. and Hagemeister, J.},
  title     = {Metrics for Assessing a Software System's Maintainability},
  booktitle = {Proceedings Conference on Software Maintenance 1992},
  publisher = {IEEE},
  pages     = {337--344},
  year      = {1992}
}

@article{ardito2020rca,
  author  = {Ardito, L. and others},
  title   = {rust-code-analysis: A Rust Library to Analyze and Extract Maintainability Information from Source Codes},
  journal = {SoftwareX},
  volume  = {12},
  pages   = {100635},
  year    = {2020}
}

\end{document}